\documentclass[twocolumn]{aastex701}

\graphicspath{{figures/}}
\usepackage{amsmath}

\shorttitle{R-modes of rapidly rotating neutron stars}
\shortauthors{Thakur \& Lim}

\begin{document}

\title{R-mode Frequencies and Growth Times of Rapidly Rotating Cold and Hot Newborn Neutron Stars in Full General Relativity}

\author[0000-0003-4189-6176]{Prashant Thakur}
\affiliation{Department of Physics, Yonsei University, Seoul 03722, South Korea}
\email[show]{prashantthakur1921@gmail.com}

\author[0000-0001-9252-823X]{Yeunhwan Lim}
\affiliation{Department of Physics, Yonsei University, Seoul 03722, South Korea}
\email{ylim@yonsei.ac.kr}

\begin{abstract}
Gravitational radiation drives the $r$-modes of rotating neutron stars unstable. An $r$-mode grows and spins the star down if its growth time is shorter than its damping time. Its frequency sets where searches look for the gravitational waves (GWs) it emits. Both quantities usually come from slow-rotation approximations, with the growth time from a leading-order Newtonian formula. We compute the $l = m = 2$ $r$-mode in full general relativity for 14 sequences of uniformly rotating cold stars with nucleonic, hyperonic and $\Delta$-resonance matter and 12 of hot newborn stars, from slow rotation to near mass shedding. To our knowledge, these are the first such results for hot newborn stars. With the rest-mass density in the leading-order formula, the ratio of the two growth times decreases overall with spin and crosses unity. For the RMF-NL and cold DD2 models, the formula therefore overestimates the GW driving by up to 47\% at 435 and 582~Hz and underestimates it by up to a factor of 2.2 near mass shedding. This change of sign is robust to the numerical uncertainties. The crossing lies at about 630--770~Hz for these models, 780--930~Hz for the softer APR4 model and 450--660~Hz for the hot stars. At 716~Hz, the spin of the fastest known pulsar, the damping time that balances the GW driving is 45--200~s. There, a second-order slow-rotation expansion overestimates the frequency by up to 19.7~Hz, and with a fitted fourth-order term by at most 8.7~Hz.
\end{abstract}


\section{Introduction} \label{sec:intro}

Rotating neutron stars (NSs) support $r$-modes, oscillations restored by the Coriolis force, which gravitational radiation drives unstable \citep{Andersson:1997xt,Friedman:1997uh}. Where internal damping is too weak, an unstable $r$-mode grows, spins the star down and emits continuous gravitational waves (CWs). The instability may therefore limit the spins of NSs, and these waves are a target of CW searches \citep{Haskell:2015iia,Rajbhandari:2021pgc}. Two key inputs to these questions are the growth time of the mode due to gravitational radiation, which must be compared with the damping time, and the gravitational-wave (GW) frequency, which sets where searches look.

In practice, both quantities come from approximations made for slow rotation. The growth time is commonly estimated with the leading-order formula of \citet[hereafter LOM98]{Lindblom:1998wf}, derived for slowly rotating Newtonian stars, and the frequency with relativistic results for slow rotation \citep{Lockitch:2002sy,Idrisy:2014qca}. The stars of interest, however, spin at hundreds of hertz, up to 716~Hz for the fastest known pulsar \citep{Hessels:2006ze}. The same formula is applied even to stars spinning at large fractions of the mass-shedding frequency, for example to assess whether the secondary component of GW190814 could be a stable, rapidly rotating NS \citep{Zhou:2020xan,S:2026mbi}. Most linear $r$-mode calculations for rapidly rotating stars have been Newtonian \citep[e.g.,][]{Yoshida:1999zp} or have used the relativistic Cowling approximation, which omits the perturbations of the spacetime, so the radiation must be estimated separately \citep{Yoshida:2004gk,Gaertig:2008uz,Kruger:2009nw,Jasiulek:2016epr}. The same approximation, applied to slowly rotating stars with a multipole estimate of the radiation, was used to compare relativistic and Newtonian growth times \citep{Kraav:2024cus} and to compute instability windows of stars with hyperonic cores \citep{Kraav:2025gfo}. Full general-relativistic (GR) calculations of rapidly rotating stars have treated $f$-modes \citep{Kruger:2019zuz,Kruger:2020ykw}. Nonlinear simulations in full GR have followed the $r$-mode of rapidly rotating stars, giving its frequency and gravitational waveform but not its growth time \citep{Stergioulas:2004helas,Yu:2026fsy}. Recently, \citet{Gao:2026lzf} computed the $r$-mode frequency and growth time in full GR along one sequence of rapidly rotating APR4 stars. They compared the growth time with the scaling of LOM98, using the mass and radius of each rotating star and a fitted coefficient. Newborn NSs, in which LOM98 studied the instability, are hot and can contain trapped neutrinos. None of these calculations includes such matter. How accurate the slow-rotation estimates themselves are at rapid rotation, for stars of different masses and compositions and for hot newborn stars, has therefore remained open.

In this Letter we compute the $l = m = 2$ $r$-mode of uniformly rotating stars in full GR, from slow rotation to close to the mass-shedding limit. We consider 14 sequences of cold stars with nucleonic, hyperonic and $\Delta$-resonance equations of state (EOSs) and 12 sequences of hot newborn stars. We use the results to test both slow-rotation estimates. To our knowledge, these are the first full-GR $r$-mode frequencies and growth times of rapidly rotating hot newborn stars, and the first full-GR $r$-mode growth times of stars with hyperons and $\Delta$ resonances. Our main finding is that the error of the LOM98 growth time changes sign with spin. For the RMF-NL and cold DD2 stars of Section~\ref{sec:models}, LOM98 overestimates the GW driving at spins of 435 and 582~Hz and underestimates it near mass shedding. With the rest-mass density, the sign changes in the hot newborn stars at lower spins, at an estimated 450--660~Hz. Section~\ref{sec:method} describes the methodology, Section~\ref{sec:results} presents and discusses the results, and Section~\ref{sec:conclusions} gives our conclusions.

\section{Methodology} \label{sec:method}

\subsection{Stellar Models} \label{sec:models}

We treat NS matter as a perfect fluid in $\beta$-equilibrium. The fluid is barotropic: its pressure $p$ depends only on its energy density $\varepsilon$, and the perturbations obey the same relation. For cold, neutrino-free stars we use three nuclear models. The nonlinear relativistic mean-field model RMF-NL \citep{Malik:2023mnx} has neutrons and protons as its only baryons, with couplings set to the posterior medians inferred by \citet{Thakur:2026dpr}. The density-dependent model DD2 \citep{Typel:2009sy} is used with nucleons only (N), with nucleons and hyperons (NY), and with nucleons, hyperons and $\Delta$ resonances (NY$\Delta$), the last two following \citet{Raduta:2022elz}. The softer APR4 model \citep{Akmal:1998cf} enters through the piecewise-polytropic fit of \citet{Read:2008iy}. In all three models the core is joined to the crust of \citet{Baym:1971pw} in a thermodynamically consistent way (Appendix~\ref{app:eos}).

Newborn stars are hot and can still contain trapped neutrinos. For them we extend nucleonic DD2 to finite temperature and take three stages of proto-NS evolution \citep{Pons:1998mm}. S1 has entropy per baryon $s = 1\,k_{\rm B}$ and lepton fraction $Y_L = 0.4$, S2 has $s = 2\,k_{\rm B}$ and $Y_L = 0.2$, and S3 has $s = 2\,k_{\rm B}$ after the neutrinos have escaped \citep{Malfatti:2019tpg,Raduta:2020fdn}. Each hot star has the baryon mass of a cold nucleonic DD2 star, the star into which it cools. Appendix~\ref{app:hot} describes these models.

For each EOS we construct sequences of uniformly rotating stars with fixed baryon number. Each sequence is characterized by the gravitational mass $M_0$ and the circumferential radius $R_0$ of its nonrotating member, obtained from the Tolman--Oppenheimer--Volkoff (TOV) equations. For RMF-NL, nucleonic DD2 and APR4 we use $M_0 = 1.4$, 1.6, 1.8 and $2.0\,M_\odot$, and for the NY and NY$\Delta$ compositions $M_0 = 1.8\,M_\odot$. The hot stars are labeled by the mass of the cold star into which they cool. We compute the rotating equilibria in full GR with a multidomain spectral solver and obtain the mass-shedding (Kepler) frequency $f_K$ of each sequence with the RNS code \citep{Stergioulas:1994ea}. We denote the angular velocity by $\Omega$ and the spin frequency by $\nu = \Omega/2\pi$. As a dimensionless measure of rotation we use
\begin{equation}
\eta = \frac{\Omega^2}{\pi G\bar\rho_0}, \qquad \bar\rho_0 = \frac{3M_0}{4\pi R_0^3}, \label{eq:eta}
\end{equation}
where $G$ is the gravitational constant and $\bar\rho_0$ is the mean density of the nonrotating star. Each sequence starts at $\eta = 0.015$, which is 109--242~Hz depending on the star, and ends close to $f_K$. Only the APR4 $2.0\,M_\odot$ sequence ends earlier, at 71\% of $f_K$.

\subsection{Oscillation Modes} \label{sec:modes}

We compute the $r$-modes by solving the linearized Einstein and fluid equations, keeping all metric perturbations, in the Hilbert gauge. The perturbations vary as $\exp(i\sigma t + im\varphi)$, where $t$ is the time measured at infinity, $\varphi$ the azimuthal angle, $m = 2$ the azimuthal number and $\sigma$ the complex angular frequency in an inertial frame. We expand them in spherical harmonics up to a maximum degree $L$ and solve the resulting eigenvalue problem with outgoing waves far from the star. We identify the $r$-mode by its velocity field, which is dominated by the axial (toroidal) component of harmonic degree $l = 2$, and follow it from spin to spin along each sequence (Appendix~\ref{app:modes}).

We define $\kappa = (\sigma + 2\Omega)/\Omega$, which is the mode frequency in the rotating frame in units of $\Omega$. For the growing $r$-modes considered here, both the real and the imaginary parts of $\sigma$ are negative. The GW frequency seen by a distant observer and the amplitude growth time due to gravitational radiation are then
\begin{equation}
f_{\rm GW} = (2 - \operatorname{Re}\kappa)\,\nu, \qquad \tau_{\rm GW} = \frac{1}{\Omega\,|\operatorname{Im}\kappa|}. \label{eq:fgw}
\end{equation}

We summarize how the frequency depends on rotation by the expansion
\begin{equation}
\operatorname{Re}\kappa \simeq \kappa_0 + \kappa_2\eta + \kappa_4\eta^2. \label{eq:kexp}
\end{equation}
The coefficients $\kappa_0$ and $\kappa_2$ come from full-GR eigenvalues at small spins, computed on slowly rotating equilibria \citep{Hartle:1967he,Hartle:1973zza,Benhar:2005gi}, and $\kappa_4$ from fits to the rapidly rotating sequences (Appendix~\ref{app:coefficients}).

\subsection{Comparison with the Leading-Order Growth Time} \label{sec:lom98}

We compare $\tau_{\rm GW}$ with the leading-order estimate of LOM98, which is based on the current-multipole radiation of the mode. For $l = m = 2$, its amplitude growth time $\tau_{\rm LOM98}$, defined as positive, is
\begin{equation}
\frac{1}{\tau_{\rm LOM98}} = \frac{32\pi}{225}\left(\frac{4}{3}\right)^{6}\frac{G\,\Omega^{6}}{c^{7}}\int_0^{R_0}\rho(r)\,r^{6}\,dr, \label{eq:lom98}
\end{equation}
where $c$ is the speed of light, $r$ the areal radius and $\rho(r)$ the mass density of the nonrotating TOV star. The integral contains no proper-volume factor. We use the rest-mass density $\rho = m_u n$, where $m_u$ is the atomic mass unit and $n$ the baryon number density. Because Equation~(\ref{eq:lom98}) is a Newtonian formula applied to a relativistic star, we also evaluate it with $\rho = \varepsilon/c^2$. We compare the two growth times through their ratio
\begin{equation}
F = \frac{\tau_{\rm GW}}{\tau_{\rm LOM98}}. \label{eq:F}
\end{equation}
Thus $F > 1$ means that Equation~(\ref{eq:lom98}) predicts too short a growth time, overestimating the GW driving, and $F < 1$ that it predicts too long a growth time. We also give $D_{\rm crit} = 1/\tau_{\rm GW}$, the amplitude damping rate that would exactly balance the GW driving. It does not involve Equation~(\ref{eq:lom98}) and therefore does not depend on the density convention.

\begin{figure*}[ht!]
\includegraphics[width=\textwidth]{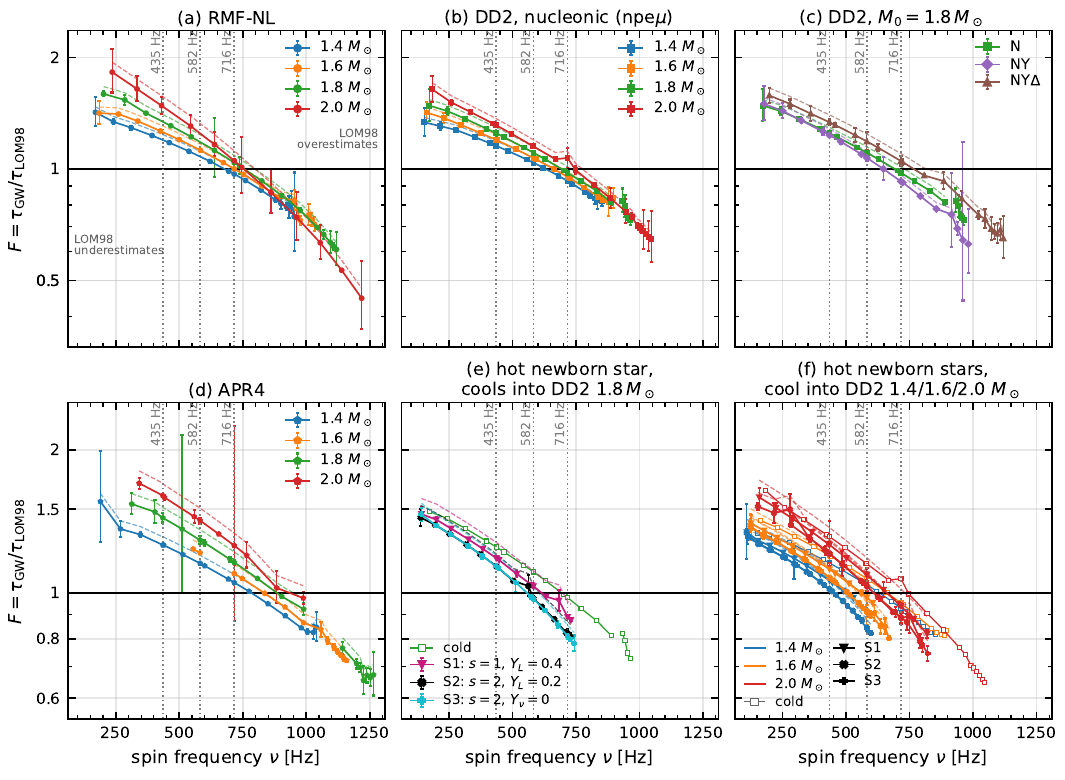}
\caption{Growth-time ratio $F=\tau_{\rm GW}/\tau_{\rm LOM98}$ versus spin frequency $\nu$ for cold (a) RMF-NL, (b) nucleonic DD2 and (d) APR4 stars with $M_0=1.4$--$2.0\,M_\odot$ and (c) DD2 N, NY and NY$\Delta$ stars with $M_0=1.8\,M_\odot$. Panels (e) and (f) show hot newborn DD2 stars (S1--S3) with the cold stars of (b) into which they cool (open squares). Here $Y_\nu$ is the net number of neutrinos per baryon. Symbols and solid lines use the rest-mass density in $\tau_{\rm LOM98}$, dashed lines the energy density. Lines join the computed points, except across spins that are not used (Appendix~\ref{app:uncert}). Error bars are numerical uncertainties. The open squares use the rest-mass density only and have no error bars. The horizontal line marks $F=1$ and dotted lines mark 435, 582 and 716~Hz.\label{fig:F}}
\end{figure*}

\begin{figure*}[ht!]
\includegraphics[width=\textwidth]{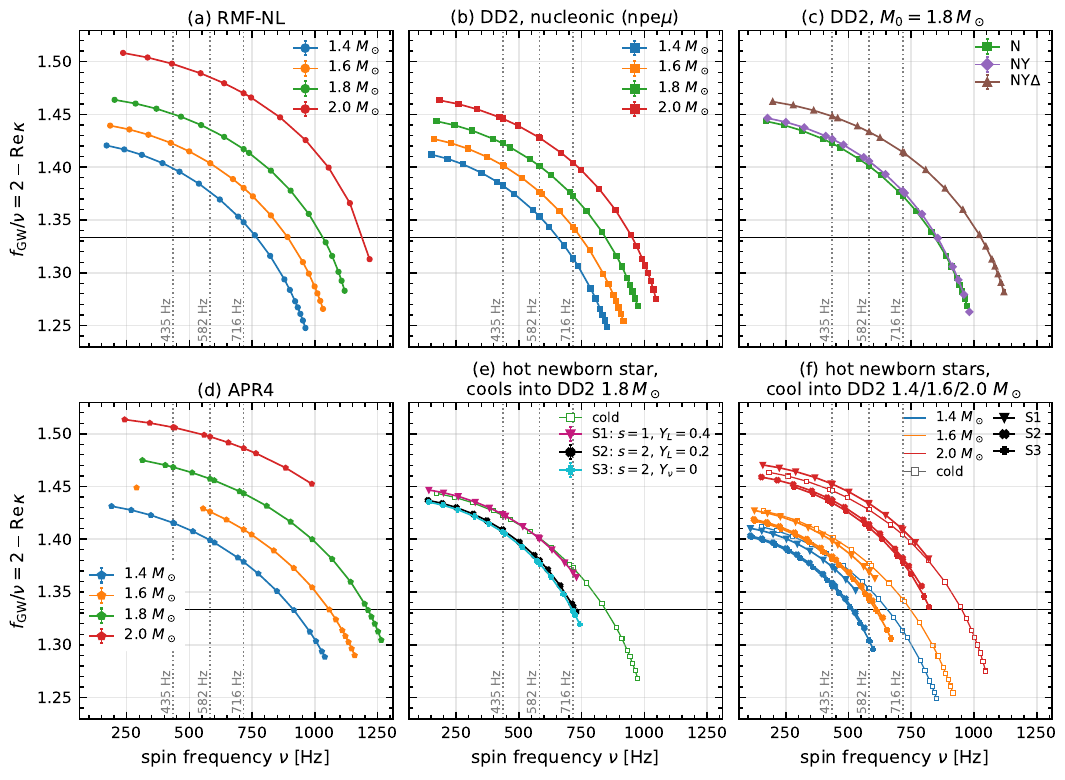}
\caption{Frequency ratio $f_{\rm GW}/\nu=2-\operatorname{Re}\kappa$ versus spin frequency $\nu$ for the stars of Figure~\ref{fig:F}, with the same panels, colors and symbols. Lines join the computed points, except across spins that are not used (Appendix~\ref{app:uncert}). Numerical uncertainties are smaller than the symbols. The horizontal line marks the Newtonian value $f_{\rm GW}/\nu=4/3$ and dotted lines mark 435, 582 and 716~Hz.\label{fig:fgw}}
\end{figure*}

\subsection{Numerical Uncertainties} \label{sec:uncert}

We estimate the numerical uncertainty of each eigenvalue empirically, by changing the resolution, the angular quadrature, the coupling cuts, the exterior domain and the equilibrium star and adding the resulting shifts (Appendix~\ref{app:uncert}). We denote the absolute uncertainty of $\operatorname{Re}\kappa$ by $E_{\rm tot}$ and the relative uncertainty of $\operatorname{Im}\kappa$ by $e$. We use a spin for frequencies only if every term of its uncertainty was determined, and for growth times only if, in addition, the angular and radial parts of $e$ are each at most 0.10 and $e < 1$. At these spins, $F$ lies between $F/(1+e)$ and $F/(1-e)$. Appendix~\ref{app:tests} tests our calculations against published results.

\section{Results and Discussion} \label{sec:results}

\begin{deluxetable}{lcccc}[h]
\tabletypesize{\footnotesize}
\tablewidth{0pt}
\tablecaption{Growth-time ratio and minimum damping rate at $\nu=716.3556$~Hz. For the sequences that reach this frequency, the table gives the ratio $F$ of the full-GR growth time to the LOM98 estimate with the rest-mass and energy densities, and the amplitude damping rate $D_{\rm crit}=1/\tau_{\rm GW}$ that balances the GW driving.\label{tab:map}}
\tablehead{\colhead{Model} & \colhead{$M_0$} & \colhead{$F$} & \colhead{$F$} & \colhead{$D_{\rm crit}$} \\
\colhead{} & \colhead{($M_\odot$)} & \colhead{($\rho=m_u n$)} & \colhead{($\varepsilon/c^2$)} & \colhead{($10^{-3}$ s$^{-1}$)}}
\startdata
RMF-NL & 1.40 & $0.969^{+0.008}_{-0.008}$ & $1.002^{+0.008}_{-0.008}$ & $7.33 \pm 0.06$ \\
RMF-NL & 1.60 & $1.001^{+0.001}_{-0.001}$ & $1.040^{+0.001}_{-0.001}$ & $8.07 \pm 0.01$ \\
RMF-NL & 1.80 & $1.041^{+0.012}_{-0.012}$ & $1.089^{+0.013}_{-0.012}$ & $8.13 \pm 0.09$ \\
RMF-NL & 2.00 & $1.053^{+0.010}_{-0.009}$ & $1.120^{+0.010}_{-0.010}$ & $6.53 \pm 0.06$ \\
DD2 (N) & 1.40 & $0.928^{+0.009}_{-0.009}$ & $0.956^{+0.009}_{-0.009}$ & $10.47 \pm 0.10$ \\
DD2 (N) & 1.60 & $0.952^{+0.003}_{-0.003}$ & $0.984^{+0.003}_{-0.003}$ & $12.31 \pm 0.04$ \\
DD2 (N) & 1.80 & $0.977^{+0.001}_{-0.001}$ & $1.014^{+0.001}_{-0.001}$ & $13.87 \pm 0.02$ \\
DD2 (N) & 2.00 & $1.071^{+0.071}_{-0.062}$ & $1.116^{+0.074}_{-0.065}$ & $13.98 \pm 0.87$ \\
DD2 (NY) & 1.80 & $0.926^{+0.005}_{-0.005}$ & $0.962^{+0.005}_{-0.005}$ & $13.14 \pm 0.07$ \\
DD2 (NY$\Delta$) & 1.80 & $1.051^{+0.030}_{-0.029}$ & $1.100^{+0.032}_{-0.030}$ & $8.44 \pm 0.24$ \\
APR4 & 1.40 & $1.051^{+0.005}_{-0.005}$ & $1.093^{+0.005}_{-0.005}$ & $4.99 \pm 0.02$ \\
APR4 & 1.60 & $1.099^{+0.001}_{-0.001}$ & $1.148^{+0.001}_{-0.001}$ & $5.58 \pm 0.01$ \\
APR4 & 1.80 & $1.160^{+0.015}_{-0.014}$ & $1.219^{+0.015}_{-0.015}$ & $5.85 \pm 0.07$ \\
APR4 & 2.00 & $1.258^{+0.989}_{-0.385}$ & $1.336^{+1.051}_{-0.408}$ & $5.52 \pm 2.43$ \\
\sidehead{Hot newborn DD2 stars}
S1 (1.8) & 1.87 & $0.889^{+0.004}_{-0.004}$ & $0.959^{+0.004}_{-0.004}$ & $16.14 \pm 0.07$ \\
S2 (1.8) & 1.86 & $0.822^{+0.016}_{-0.015}$ & $0.873^{+0.017}_{-0.016}$ & $21.32 \pm 0.40$ \\
S3 (1.8) & 1.85 & $0.811^{+0.010}_{-0.010}$ & $0.856^{+0.010}_{-0.010}$ & $22.01 \pm 0.26$ \\
S1 (2.0) & 2.08 & $0.937^{+0.005}_{-0.005}$ & $1.019^{+0.006}_{-0.006}$ & $15.97 \pm 0.09$ \\
S2 (2.0) & 2.07 & $0.888^{+0.026}_{-0.024}$ & $0.949^{+0.027}_{-0.026}$ & $20.39 \pm 0.57$ \\
S3 (2.0) & 2.06 & $0.883^{+0.024}_{-0.023}$ & $0.938^{+0.026}_{-0.025}$ & $20.91 \pm 0.56$
\enddata
\tablecomments{Uncertainties are empirical numerical estimates. Hot stars: mass after cooling in parentheses.}
\end{deluxetable}

Figure~\ref{fig:F} shows how the ratio $F$ of the full-GR growth time to the LOM98 estimate, evaluated with the rest-mass density, depends on spin. In all ten RMF-NL and cold DD2 sequences, $F$ is larger than unity at low spin, decreases overall with spin, and falls below unity well before the mass-shedding limit. The central values cross unity at an estimated 630--770~Hz. Since $\tau_{\rm LOM98}$ scales exactly as $\Omega^{-6}$, this decrease means that the full-GR driving grows faster with spin than the $\Omega^{6}$ law of Equation~(\ref{eq:lom98}), so the error of the estimate changes sign. At 435 and 582~Hz, the spins of XTE~J1751$-$305 and 4U~1636$-$536 \citep{Strohmayer:2013hya,Strohmayer:2014vga}, the ten stars have $F=1.16$--1.47 and 1.04--1.25, respectively, so LOM98 overestimates their driving by up to 47\%. At 716~Hz, the spin of PSR~J1748$-$2446ad \citep{Hessels:2006ze}, $F=0.93$--1.07 for the ten stars (Table~\ref{tab:map}). This near-agreement occurs close to the model-dependent crossings. Table~\ref{tab:map} also gives $D_{\rm crit}$ at this spin, $(6.5$--$14.0)\times10^{-3}$~s$^{-1}$ for the ten stars, which corresponds to growth times of 72--153~s. Across these stars, $D_{\rm crit}$ increases with $M_0R_0^4$, the combination suggested by the $r^6$ weighting in Equation~(\ref{eq:lom98}), so the larger nucleonic DD2 stars need 1.4--2.1 times the damping of RMF-NL stars of the same mass. The more compact APR4 stars need less damping, with $D_{\rm crit}=(5.0$--$5.9)\times10^{-3}$~s$^{-1}$ and growth times of 171--200~s. The hot stars are larger and need more damping, with $D_{\rm crit}=(16.0$--$22.0)\times10^{-3}$~s$^{-1}$ and growth times of 45--63~s. At the same baryon mass, the hotter stars S2 and S3 need 1.28--1.36 times the damping of S1. At the highest spins shown for the ten stars (96.4\%--99.8\% of $f_K$), $F=0.45$--0.83, so the full-GR driving is up to 2.2 times as large as the estimate. Up to about 650~Hz, the central values of $F$ at a given spin increase with mass within each EOS and are larger for the more compact RMF-NL stars than for DD2 stars of the same mass (Figures~\ref{fig:F}(a) and \ref{fig:F}(b)). At $1.8\,M_\odot$ (Figure~\ref{fig:F}(c)), hyperons lower $F$ by up to 7\% between 300 and 800~Hz relative to the nucleonic star. Hyperons together with $\Delta$ resonances make the star more compact, with $R_0=12.0$ instead of 13.2~km, and raise $F$ by about 7\%. For the more compact APR4 stars (Figure~\ref{fig:F}(d)), the central values of $F$ cross unity at higher spins, at an estimated 780--930~Hz. At 716~Hz, $F = 1.05$--1.26, larger than for the RMF-NL and DD2 stars of the same mass (Table~\ref{tab:map}). Including the uncertainties, $F$ stays above unity at this spin for the 1.4--$1.8\,M_\odot$ APR4 stars, so LOM98 overestimates their driving. Using $\varepsilon/c^2$ in Equation~(\ref{eq:lom98}) (dashed lines) increases $F$ by 3.0\%--6.4\%, reflecting the larger $r^6$-weighted density integral of the nonrotating star. The error bars propagate the relative uncertainty $e$ of $\operatorname{Im}\kappa$. It is below 5\% for most points, with larger values arising mainly from angular-resolution and coupling-cut sensitivity (Appendix~\ref{app:uncert}). Including these uncertainties, $F$ stays above unity at 435 and 582~Hz for both densities in every cold star where it is determined. Its upper limit with the rest-mass density stays below unity at the highest spin of each RMF-NL and cold DD2 sequence.

For the less compact hot newborn stars (Figures~\ref{fig:F}(e) and \ref{fig:F}(f)), the central values of $F$ cross unity at lower spins, at an estimated 450--660~Hz. Compared with the cold star into which each star cools, the crossing moves down by 80--130~Hz for S1 and by 120--180~Hz for the hotter stars S2 and S3. Including the uncertainties, $F$ of every hot star stays above unity at 435~Hz for both densities, and below unity at its highest spin shown for the rest-mass density. At 716~Hz, the hot stars in Table~\ref{tab:map} have $F=0.81$--0.94, while the cold nucleonic 1.8 and $2.0\,M_\odot$ DD2 stars have $F=0.98$ and 1.07. For these hot stars, LOM98 underestimates the driving at this spin by up to 19\%. Using the energy density $\varepsilon/c^2$ increases $F$ by 4.3\%--8.7\%. For S1 (1.4) and S1 (1.6), $F$ then stays above unity at all spins shown, up to 529 and 605~Hz, respectively.

Figure~\ref{fig:fgw} shows the ratio $f_{\rm GW}/\nu=2-\operatorname{Re}\kappa$, which sets the GW frequency targeted by CW searches. At low spin this ratio approaches $2-\kappa_0=1.40$--1.51. Since $\kappa_0=0.487$--0.595 (Table~\ref{tab:kappa} in Appendix~\ref{app:coefficients}) is 11\%--27\% below the Newtonian value $2/3$, the ratio is 5\%--13\% above the Newtonian $4/3$. At a given spin, $f_{\rm GW}/\nu$ increases with mass within each EOS and is larger for RMF-NL than for DD2 stars of the same mass (Figures~\ref{fig:fgw}(a) and \ref{fig:fgw}(b)). The more compact APR4 stars have even larger values (Figure~\ref{fig:fgw}(d)). The same ordering appears in $2-\kappa_0$, since $\kappa_0$ falls with mass and, at the same mass, is lower for more compact stars. In every sequence, $f_{\rm GW}/\nu$ decreases monotonically as the spin increases. In the ten RMF-NL and cold DD2 sequences, it falls by 11.5\%--13.0\% from the lowest spin shown, at 150--240~Hz, to the highest one, at 97.7\%--99.8\% of $f_K$. This decrease is described by the positive coefficients $\kappa_2=0.228$--0.289 and, where it is determined, $\kappa_4=0.107$--0.162. At 435, 582 and 716~Hz, the ten stars give $f_{\rm GW}=602$--652, 788--865 and 941--1053~Hz, respectively. The APR4 stars give $f_{\rm GW}=616$--656, 815--872 and 988--1065~Hz. These differences between stars, up to 13\% at 716~Hz, are far larger than the numerical uncertainties, which stay below 2~Hz. At $1.8\,M_\odot$ (Figure~\ref{fig:fgw}(c)), hyperons raise $f_{\rm GW}/\nu$ by only about 0.3\% between 300 and 800~Hz, whereas hyperons together with $\Delta$ resonances raise it by 1.5\%--3.7\%.

Figures~\ref{fig:fgw}(e) and \ref{fig:fgw}(f) compare the hot newborn stars with the cold stars into which they cool. At the same spin, $f_{\rm GW}/\nu$ differs by at most 1.0\% for S1. For the hotter stars S2 and S3, it is lower by up to 4.0\%, and the difference grows with spin. Table~\ref{tab:kappa} lists $\kappa_0$, $\kappa_2$ and $\kappa_4$ where they are determined, and Figure~\ref{fig:df} tests the truncated expansion. For the ten RMF-NL and cold DD2 stars (Figures~\ref{fig:df}(a)--(c)), the expansion with $\kappa_0$ and $\kappa_2$ alone overestimates $f_{\rm GW}$ at 716~Hz by up to 12.6~Hz. Adding the fitted $\kappa_4$ term reduces this to at most 4.1~Hz. For the 1.4 and $1.6\,M_\odot$ APR4 stars (Figure~\ref{fig:df}(d)), these errors are at most 4.3 and 0.8~Hz, respectively. For the hot stars that reach 716~Hz (Figures~\ref{fig:df}(e) and \ref{fig:df}(f)), these errors are at most 19.7 and 8.7~Hz, respectively.

\section{Conclusions} \label{sec:conclusions}

We have computed the $l = m = 2$ $r$-mode of uniformly rotating NSs in full GR, from slow rotation to close to the mass-shedding limit. We considered 14 sequences of cold stars with nucleonic, hyperonic and $\Delta$-resonance matter and 12 sequences of hot newborn stars. The error of the widely used leading-order growth time of LOM98 changes sign with spin. With the rest-mass density in Equation~(\ref{eq:lom98}), this formula overestimates the GW driving of the RMF-NL and cold DD2 stars by up to 47\% at 435 and 582~Hz. It nearly agrees with the full result at 716~Hz, close to the crossings at 630--770~Hz. Near mass shedding, it underestimates the driving by up to a factor of 2.2. For these stars, the change of sign holds for both densities in Equation~(\ref{eq:lom98}) and all three compositions, and with the rest-mass density it is robust to the numerical uncertainties. In the more compact APR4 stars, the crossings move up to 780--930~Hz, and in the hot newborn stars down to 450--660~Hz. The slow-rotation expansion of the frequency also loses accuracy at rapid rotation. With $\kappa_2$ it overestimates $f_{\rm GW}$ at 716~Hz by up to 12.6~Hz in the cold stars and 19.7~Hz in the hot stars. Adding the fitted $\kappa_4$ term, where it is determined, reduces these errors to at most 4.1 and 8.7~Hz. Near mass shedding, however, neither expansion matches the full-GR frequencies within their numerical uncertainty.

Estimates of the $r$-mode instability of rapidly spinning stars should therefore compare the damping rate with the full-GR driving rate $D_{\rm crit}=1/\tau_{\rm GW}$ rather than with the LOM98 rate itself. This rate equals $1/(F\tau_{\rm LOM98})$ with the same reference star and density in Equation~(\ref{eq:lom98}). For CW searches, the differences between our models, up to 13\% in $f_{\rm GW}$ at 716~Hz, far exceed the error of the expansion with $\kappa_4$. Our models are perfect fluids, so they contain the GW driving but no viscous damping, and whether a given star is unstable requires comparing a damping model with $D_{\rm crit}$. Natural next steps are to include viscosity, superfluid mutual friction, stratified matter and differential rotation.

\begin{acknowledgments}
P.~T. and Y.~L. are supported by a National Research Foundation of Korea (NRF) grant funded by the Korean government (MSIT) (No.~RS-2024-00457037). P.~T. was also supported in part by the Yonsei University Research Fund (Yonsei University Frontier Fellowship for Postdoctoral Researchers) in 2025. Y.~L. acknowledges support from the Global--Learning \& Academic Research Institution for Master's and PhD Students, and Postdocs (LAMP) Program through a National Research Foundation of Korea (NRF) grant funded by the Ministry of Education (No.~RS-2024-00442483). We thank D.~I. Jones for many helpful comments and suggestions. The AI assistants Claude Code by Anthropic and Codex by OpenAI helped write and check the codes and the text. The authors take full responsibility for the content. The data and codes that reproduce every figure and table are available at \url{https://github.com/prashantstar123/rmode-newborn-neutron-stars}.
\end{acknowledgments}

\clearpage
\appendix
\vspace{-0.8\baselineskip}
\section{Numerical methodology and tests} \label{app:numerics}

\subsection{Equations of State and Equilibrium Stars} \label{app:eos}

\looseness=-1 The RMF-NL model \citep{Malik:2023mnx} couples nucleons to $\sigma$, $\omega$ and $\rho$ mesons, with nonlinear $\sigma$ and $\omega$ self-interactions and an $\omega$--$\rho$ coupling. DD2 uses the density-dependent couplings, meson masses and nucleon masses of \citet{Typel:2009sy}. For hyperons and $\Delta$ resonances we follow \citet{Raduta:2022elz}. Relative to the nucleon values, the $\sigma$ couplings are 0.6154, 0.4740, 0.3259 and 1.2 for $\Lambda$, $\Sigma$, $\Xi$ and $\Delta$, and the $\omega$ couplings are $2/3$, $2/3$, $1/3$ and 1.1. The hyperons also couple to the $\phi$ meson with the SU(6) ratios of \citet{Marques:2017zju}, and every baryon couples to the $\rho$ meson through its isospin. We adopt masses of 1020~MeV for the $\phi$ and 1116, 1193, 1318 and 1232~MeV for the $\Lambda$, $\Sigma$, $\Xi$ and $\Delta$. With electrons and muons, our nucleonic table agrees with the CompOSE table of DD2 \citep{Typel:2013rza} to $1.5\times10^{-5}$ in pressure at $n = 0.1$--1.0~fm$^{-3}$. The CompOSE table of \citet{Raduta:2022elz} has electrons but no muons. With the same leptons, our model reproduces that table at $n = 0.1$--1.2~fm$^{-3}$ to better than $10^{-6}$ in pressure when each species appears only after it is favored by about 4~MeV. With each species at its equilibrium onset, as in our tables, the difference is up to 0.6\% just above each onset. Both mean-field models contain electrons and muons in $\beta$-equilibrium. We represent APR4 \citep{Akmal:1998cf} by the four-parameter piecewise polytrope of \citet{Read:2008iy} above $n = 0.04$~fm$^{-3}$. Each cold core table starts at $n = 0.04$~fm$^{-3}$. It is joined to the crust of \citet{Baym:1971pw}, which we use up to $n = 0.005728$~fm$^{-3}$, by a cubic Hermite interpolation of $\varepsilon(n)$ with end slopes equal to the baryon chemical potential $(\varepsilon + p)/n$. For APR4 this cubic would make the pressure fall with density in part of the bridge, so we use instead a convex exponential form of $\varepsilon(n)$ with the same end values and slopes. In both forms, the pressure is $p = n\,d\varepsilon/dn - \varepsilon$, as the first law of thermodynamics requires at zero temperature. Because the end values and slopes match the crust and core tables, $\varepsilon$, $p$ and the chemical potential are continuous at both joins. Our codes use only the relation $\varepsilon(p)$ and obtain $n$ from the same law, $d\ln n = d\varepsilon/(\varepsilon + p)$. The perturbations obey the same relation.

\looseness=-1 Along each sequence, the total baryon number is fixed to that of the nonrotating reference star. The $1.6\,M_\odot$ stars of RMF-NL, nucleonic DD2 and APR4 have $M_0 = 1.59969\,M_\odot$. Our rotating equilibria use quasi-isotropic coordinates, as does the RNS code \citep{Stergioulas:1994ea}. For the four RMF-NL sequences, we compared them with RNS at the same central energy density and axis ratio, extrapolating from its three finest grids where possible and otherwise using the finest grid. The gravitational mass, baryon number and equatorial circumferential radius agree to within $6\times10^{-5}$, and the angular velocity and angular momentum to within $2\times10^{-4}$ above 500~Hz. At lower spins, where the RNS angular velocity at fixed axis ratio converges slowly, a three-grid extrapolation at fixed angular velocity for the $1.6\,M_\odot$ sequence at 261--426~Hz agrees to within $1.2\times10^{-5}$ in mass and baryon number. RNS also gives the mass-shedding frequency $f_K$ of every sequence at fixed baryon number (Table~\ref{tab:kappa}). Our highest computed spins lie at 99.1\%--99.8\% of $f_K$ for the RMF-NL and cold DD2 sequences, at 95.6\%--99.3\% for the APR4 1.4--$1.8\,M_\odot$ sequences and at 97.1\%--99.4\% for the hot sequences. The APR4 $2.0\,M_\odot$ sequence ends at 71\% of $f_K$, because at higher spins other states lie too close to the $r$-mode.

\vspace{-0.3\baselineskip}
\subsection{Mode Calculation and Identification} \label{app:modes}

\looseness=-1 Following \citet{Kruger:2020ykw}, we describe the metric perturbation $h_{ab}$ by its trace-reversed form $\phi_{ab} = h_{ab} - \frac{1}{2} g_{ab} g^{cd} h_{cd}$ and impose the Hilbert gauge, $\nabla^b \phi_{ab} = 0$. The linearized Einstein equations then become
\begin{equation}
\Box\phi_{ab} + 2R_{acbd}\,\phi^{cd} + R\,\phi_{ab} - R_a{}^{c}\phi_{cb} - R_b{}^{c}\phi_{ac} - g_{ab}R_{cd}\,\phi^{cd} = -16\pi\,\delta T_{ab}, \label{eq:einstein}
\end{equation}
where $g_{ab}$ is the equilibrium metric, $\Box$ its wave operator, $R_{abcd}$, $R_{ab}$ and $R$ its Riemann tensor, Ricci tensor and scalar curvature, $\delta T_{ab}$ the perturbed energy-momentum tensor, and $G = c = 1$. The fluid is described by the perturbations of the log-enthalpy $H = \ln[(\varepsilon + p)/n]$ and of the fluid four-velocity $u^a$, which obey the linearized forms of baryon conservation, $\nabla_a(n u^a) = 0$, and of the Euler equation, $u^b\nabla_b u_a + (\delta_a^b + u_a u^b)\nabla_b H = 0$. For perturbations proportional to $\exp(i\sigma t + im\varphi)$, the 14 unknowns are the ten components of $\phi_{ab}$, $\delta H$ and three velocity components. They satisfy a linear system on the meridional plane that is quadratic in $\sigma$, $(A_0 + \sigma A_1 + \sigma^2 A_2)\,\mathbf{y} = 0$, where $\mathbf{y}$ holds their expansion coefficients. Whereas \citet{Kruger:2020ykw} evolved their equations in time, we solve this eigenvalue problem, which gives the complex frequency, and hence the growth time, directly. The solutions are regular at the center. At the surface, the Lagrangian pressure perturbation vanishes and the metric perturbation is matched across the displaced surface. In the exterior we write $\phi_{ab} = \exp(-i\sigma\Theta)\,\psi_{ab}$, where $\Theta$ vanishes at the surface and equals the tortoise coordinate far from the star. The last domain is compactified to infinity. The outgoing-wave condition then reduces to regularity of $\psi_{ab}$ at infinity, which the radial basis imposes automatically. We solve the gauge-reduced equations and check the gauge condition afterwards. For RMF-NL eigenvectors with $L \geq 9$ at $\eta = 0.05$ and at 716~Hz, relative to the size of their terms, the root-mean-square gauge residual is below $10^{-5}$ in the core and at most $5\times10^{-4}$ elsewhere. For the unreduced Einstein equations, the same measure is below $2\times10^{-3}$.

\looseness=-1 Each field is expanded in the scalar, vector and tensor harmonics with $m = 2$ and the equatorial parity of the $r$-mode. These are axial harmonics of even degree $l \geq 2$ and polar harmonics of odd degree $l \geq 3$, up to $l = L$. The equations are projected onto the same harmonics by Gauss--Legendre quadrature with $2L + 16$ points. The radial coordinate is fitted to the surface and to every EOS join, and each star is divided into 28--37 radial domains. These are a regular core, fluid shells, two exterior domains and 20--26 shells in the crust or in the low-density layers of the hot stars. The production runs use $L = 8$ and 9 with 16, 20 and 24 Chebyshev points per domain, and $L = 10$ and 11 with 16 points. The compactified domain has 30, 40 and 50 points instead. Runs with $L = 12$ and 13 are added at the highest spins of nine of the ten RMF-NL and cold DD2 sequences and at most spins of the $1.6\,M_\odot$ RMF-NL star. They are also added at the lowest spin of the cold $2.0\,M_\odot$ DD2 star. At each spin, a shift-invert search returns the 24 eigenvalues nearest a guess. A coarse run with $L = 8$ starts from an estimate of $\kappa$ along the sequence and keeps only candidates within 0.012 of it in $\operatorname{Re}\kappa$, or 0.03 at $\eta \geq 0.3$. So do all $L = 8$ runs of the 1.4, 1.8 and $2.0\,M_\odot$ RMF-NL stars. Other runs start from the coarse result or an accepted run at another truncation, with a limit of 0.003, or 0.01 at $\eta \geq 0.42$. We select the candidate with the largest axial $l = 2$ fraction of the squared velocity. Among the candidates with at least half that fraction, the one with the largest $|\operatorname{Im}\kappa|$ replaces it if this value is at least three times larger and at least $10^{-8}$. We refine the selected candidate by Newton iteration. When selecting the mode in the rapidly rotating runs, we reject a candidate if another candidate has an opposite-sign imaginary part and differs by less than $10^{-5}$ in $\operatorname{Re}\kappa$. A result is accepted only if its axial $l = 2$ fraction is at least 0.85, it grows, and no other state within 0.005 in $\operatorname{Re}\kappa$ has at least a tenth of its $|\operatorname{Im}\kappa|$. Candidates rejected by the opposite-sign rule do not count in this test. To suppress spurious states that would cross the $r$-mode, coupling cuts remove the couplings between the highest velocity harmonic, $l = L$, and the other velocity harmonics in selected radial ranges. We also discard the NY star's $L = 13$ run at its highest spin, because removing the couplings of the two highest velocity harmonics in the core changes its $\kappa$ by $8\times10^{-4}$. The same test changes $\kappa$ by less than $3\times10^{-6}$ in every other tested $L = 12$ and 13 run. The reported $\operatorname{Re}\kappa$ is the median over the accepted runs with 16 points, corrected by the median change from 16 points to the finest radial grid at $L = 8$ and 9. The imaginary part, $\operatorname{Im}\kappa$, is taken from the finest accepted run at $L = 9$, or at $L = 8$ if only $L = 8$ enters this correction. In the slow-rotation calculation of $\kappa_0$ and $\kappa_2$, the mode is identified instead by its velocity overlap with a reference solution, which must exceed 0.98. For the cold $2.0\,M_\odot$ DD2 sequence, the adopted runs at the highest slow spin overlap with the reference by 0.978. We trace this to the reference, a coarse solution at the highest slow spin whose axial $l = 2$ fraction is 0.964, while the adopted solution has 0.991. The reference affects only the selection, not the computed eigenvalue. The uncertainty of $\kappa_2$ includes its shift of $1.3\times10^{-5}$ in an $L = 8$ sensitivity test without coupling cuts.

\vspace{-0.3\baselineskip}
\subsection{Frequency Coefficients} \label{app:coefficients}

\begin{deluxetable*}{lcccc@{\hspace{2.2em}}cc}
\tablewidth{0pt}
\tablecaption{Nonrotating reference stars and $r$-mode frequency coefficients. For each sequence, $M_0$ and $R_0$ are the gravitational mass and circumferential radius of the nonrotating star, $f_K$ is the Kepler frequency at fixed baryon number, and the coefficients describe $\operatorname{Re}\kappa\simeq\kappa_0+\kappa_2\eta+\kappa_4\eta^2$ with $\eta=\Omega^2/(\pi G\bar\rho_0)$.\label{tab:kappa}}
\tablehead{\colhead{Model} & \colhead{$M_0$ ($M_\odot$)} & \colhead{$R_0$ (km)} & \colhead{$f_K$ (Hz)} & \colhead{$\kappa_0$} & \colhead{$\kappa_2$} & \colhead{$\kappa_4$}}
\startdata
RMF-NL & 1.40 & 12.23 & 965 & 0.57570 & $0.2454548 \pm 0.0000054$ & $0.1175 \pm 0.0056$ \\
RMF-NL & 1.60 & 12.11 & 1043 & 0.55695 & $0.238899 \pm 0.000032$ & $0.1293 \pm 0.0060$ \\
RMF-NL & 1.80 & 11.86 & 1127 & 0.53265 & $0.23061 \pm 0.000015$ & $0.1497 \pm 0.0136$ \\
RMF-NL & 2.00 & 11.08 & 1229 & 0.48738 & $0.28880 \pm 0.00003$ & \nodata \\
DD2 (N) & 1.40 & 13.17 & 871 & 0.58422 & $0.2546054 \pm 0.0000070$ & $0.1068 \pm 0.0066$ \\
DD2 (N) & 1.60 & 13.21 & 931 & 0.56951 & $0.2507136 \pm 0.0000083$ & $0.1125 \pm 0.0062$ \\
DD2 (N) & 1.80 & 13.20 & 990 & 0.55278 & $0.243871 \pm 0.000010$ & $0.1197 \pm 0.0088$ \\
DD2 (N) & 2.00 & 13.11 & 1052 & 0.53301 & $0.234968 \pm 0.000029$ & $0.1261 \pm 0.0115$ \\
DD2 (NY) & 1.80 & 12.94 & 991 & 0.54982 & $0.242757 \pm 0.000070$ & $0.1623 \pm 0.0147$ \\
DD2 (NY$\Delta$) & 1.80 & 12.02 & 1122 & 0.53445 & $0.22774 \pm 0.00012$ & $0.1261 \pm 0.0182$ \\
APR4 & 1.40 & 11.37 & 1087 & 0.56515 & $0.2358525 \pm 0.0000054$ & $0.1049 \pm 0.0052$ \\
APR4 & 1.60 & 11.30 & 1178 & 0.54418 & $0.22955 \pm 0.00026$ & $0.1129 \pm 0.0097$ \\
APR4 & 1.80 & 11.16 & 1274 & 0.51846 & $0.220 \pm 0.045$ & \nodata \\
APR4 & 2.00 & 10.89 & 1383 & \nodata & \nodata & \nodata \\
\sidehead{Hot newborn DD2 stars}
S1 (1.4) & 1.46 & 16.63 & 599 & 0.58738 & $0.1481832 \pm 0.0000047$ & $0.0502 \pm 0.0028$ \\
S2 (1.4) & 1.45 & 16.62 & 597 & 0.59413 & $0.177648 \pm 0.000030$ & \nodata \\
S3 (1.4) & 1.44 & 16.20 & 619 & 0.59511 & $0.1947380 \pm 0.0000039$ & $0.0862 \pm 0.0026$ \\
S1 (1.6) & 1.66 & 15.88 & 693 & 0.57031 & $0.160028 \pm 0.000024$ & $0.0583 \pm 0.0071$ \\
S2 (1.6) & 1.65 & 16.03 & 679 & 0.57841 & $0.185654 \pm 0.000029$ & \nodata \\
S3 (1.6) & 1.65 & 15.72 & 698 & 0.57957 & $0.19980386 \pm 0.00000089$ & $0.0930 \pm 0.0028$ \\
S1 (1.8) & 1.87 & 15.25 & 786 & 0.55079 & $0.167824 \pm 0.000051$ & $0.0700 \pm 0.0042$ \\
S2 (1.8) & 1.86 & 15.50 & 761 & 0.56025 & $0.1897964 \pm 0.0000053$ & $0.0915 \pm 0.0097$ \\
S3 (1.8) & 1.85 & 15.28 & 776 & 0.56166 & $0.201452 \pm 0.000044$ & $0.1006 \pm 0.0055$ \\
S1 (2.0) & 2.08 & 14.61 & 884 & 0.52701 & $0.1728 \pm 0.0059$ & \nodata \\
S2 (2.0) & 2.07 & 14.94 & 848 & 0.53821 & $0.19123 \pm 0.00013$ & $0.1039 \pm 0.0080$ \\
S3 (2.0) & 2.06 & 14.79 & 859 & 0.54004 & $0.20063 \pm 0.00061$ & $0.1146 \pm 0.0157$
\enddata
\tablecomments{$\kappa_0$ and $\kappa_2$ are from the slow-rotation calculation and $\kappa_4$ from fits to the rapidly rotating sequences. Uncertainties are empirical numerical estimates. The uncertainty of $\kappa_0$ is at most $1\times10^{-5}$, except $2\times10^{-5}$ for RMF-NL $2.0\,M_\odot$, $4\times10^{-5}$ for S1 (2.0) and $1.5\times10^{-4}$ for APR4 $1.8\,M_\odot$. Dots mark values that are not determined. Hot stars: mass after cooling in parentheses.}
\end{deluxetable*}

\begin{figure*}[ht!]
\includegraphics[width=\textwidth]{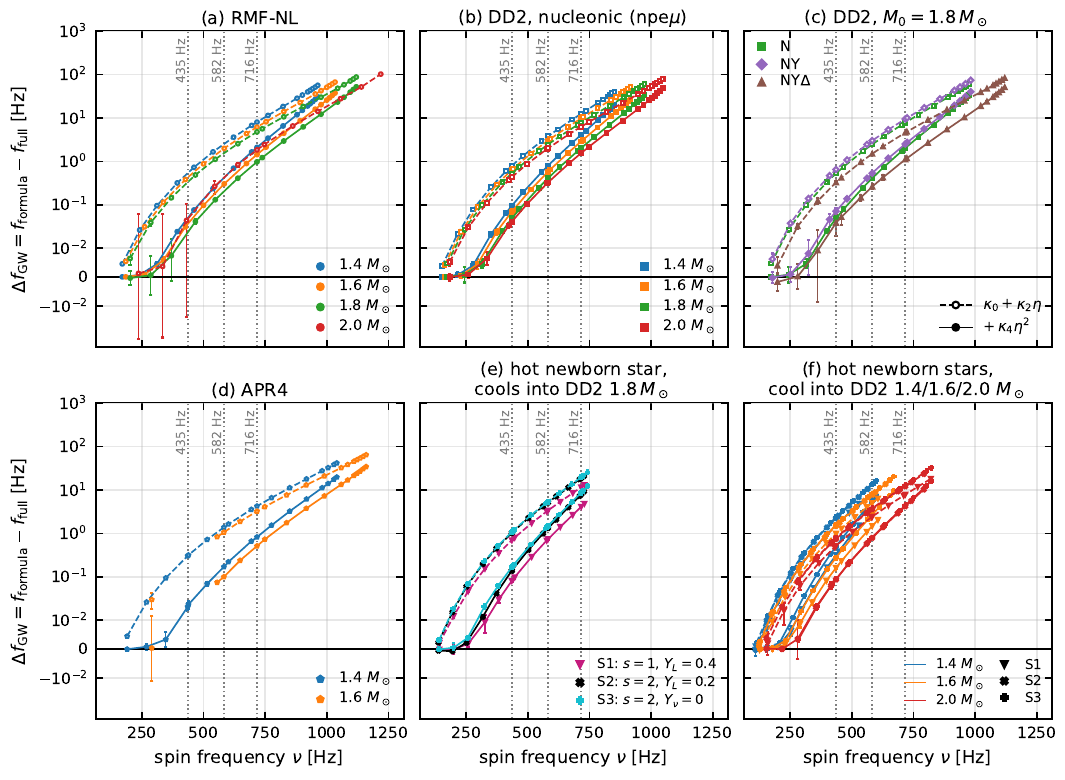}
\caption{Frequency residual $\Delta f_{\rm GW}=f_{\rm formula}-f_{\rm full}=(\operatorname{Re}\kappa-\kappa_s)\nu$ of the truncated expansions versus spin frequency $\nu$, with the coefficients of Table~\ref{tab:kappa}. Dashed lines and open symbols show $\kappa_s=\kappa_0+\kappa_2\eta$. Solid lines and filled symbols show $\kappa_s=\kappa_0+\kappa_2\eta+\kappa_4\eta^2$, where $\kappa_4$ is determined. The panels, colors, symbols and dotted lines are as in Figure~\ref{fig:F}. Panel (d) shows only the 1.4 and $1.6\,M_\odot$ APR4 stars, and panels (e) and (f) do not repeat the cold stars of panel (b). The coefficient $\kappa_4$ is fitted to these same sequences. Error bars show only the eigenvalue uncertainty. The horizontal line marks $\Delta f_{\rm GW}=0$, and the vertical axis is linear for $|\Delta f_{\rm GW}|<0.01$~Hz.\label{fig:df}}
\end{figure*}

\looseness=-1 For $\kappa_0$ and $\kappa_2$, we solve the mode equations of Appendix~\ref{app:modes} on slowly rotating equilibria that include rotation to second order and frame dragging to third order in $\Omega$ \citep{Hartle:1967he,Hartle:1973zza,Benhar:2005gi}, at six spins, $\eta = 0.0025, 0.005, \ldots, 0.015$. We fit the results by least squares with $\operatorname{Re}\kappa = \kappa_0 + \kappa_2\eta + \alpha\,\eta^2$, where $\alpha$ is a free coefficient. The $2.0\,M_\odot$ RMF-NL star, 0.7\% below the maximum mass, uses half these values, $\eta = 0.00125$--0.0075, because near the maximum mass the slow-rotation expansion of the equilibrium at fixed baryon number holds only to smaller spins. We repeat these fits for several angular truncations and radial grids. For the APR4 $2.0\,M_\odot$ star, the slow-rotation solutions at the two lowest spins fail the identification test of Appendix~\ref{app:modes}, because other states lie close to the mode, so we give no coefficients for this star. Spurious states of the truncated system cross the $r$-mode in the 1.8 and $2.0\,M_\odot$ RMF-NL stars, the cold $2.0\,M_\odot$ DD2 star, the NY and NY$\Delta$ stars, the 1.6 and $1.8\,M_\odot$ APR4 stars, and the hot stars S1 (1.8) and S1--S3 (2.0). For these stars, we use the coupling cut of Appendix~\ref{app:modes} and compare several placements of the cut. The uncertainty of each coefficient is the sum of the largest change between radial grids, taken for the $1.6\,M_\odot$ RMF-NL star from an earlier estimate at fixed truncation, and the largest change between angular truncations or cut placements. For the RMF-NL and cold DD2 stars, the uncertainty of $\kappa_0$ is at most $5\times10^{-6}$, the value we adopt, except $1\times10^{-5}$ for the NY$\Delta$ star and $2\times10^{-5}$ for the $2.0\,M_\odot$ RMF-NL star. For the APR4 and hot stars, it is at most $1\times10^{-5}$, except $4\times10^{-5}$ for S1 (2.0) and $1.5\times10^{-4}$ for the APR4 $1.8\,M_\odot$ star. For the $2.0\,M_\odot$ RMF-NL star, the uncertainties of $\kappa_0$ and $\kappa_2$ instead cover the range of the fits with $L = 10$ and 11 on each of three radial grids, which give $\kappa_2 = 0.28880 \pm 3\times10^{-5}$. As a consistency check, we fitted cubic polynomials to the eigenvalues of the rapidly rotating calculation at five spins, $\eta = 0.002$--0.05, each time on one fixed grid with $L = 9$, 10 or 12, 16--24 radial points and one coupling cut. Over the eight grids on which every eigenvalue has $\operatorname{Im}\kappa < 0$ and an axial $l = 2$ fraction of at least 0.85, these fits give $\kappa_2 = 0.2885 \pm 0.0031$ (median and half-range), in agreement with the slow-rotation value.

\looseness=-1 We estimate $\kappa_4$ from least-squares fits of $\operatorname{Re}\kappa = \kappa_0 + \kappa_2\eta + \kappa_4\eta^2 + \kappa_6\eta^3 + \ldots$ to each rapidly rotating sequence. Each residual is normalized by the larger of $E_{\rm tot}$ and $2\times10^{-6}$, and Gaussian penalty terms keep $\kappa_0$ and $\kappa_2$ close to their slow-rotation values within their uncertainties. Spins with an incomplete uncertainty budget are excluded. We use three or four terms beyond $\kappa_2$ and maximum spins $\eta_{\max} = 0.20$, 0.25, 0.30, 0.35 or the full sequence. We keep the fits with at least two degrees of freedom and $\chi^2/{\rm dof} \leq 1.5$. Here $\chi^2$ is the sum of the squared normalized residuals, and dof is the number of spins minus the number of terms beyond $\kappa_2$. The quoted $\kappa_4$ is the median over these fits. Its uncertainty adds two parts in quadrature. The first is the larger of the formal error of the fit closest to the median and half the spread of the fits. The second is the change in the $\kappa_4$ of that fit when $\kappa_0$ and $\kappa_2$ are fixed at their slow-rotation values. When two fits are equally close to the median, we take the larger uncertainty. We call $\kappa_4$ determined if its uncertainty is at most 30\% of its magnitude. This fails for the $2.0\,M_\odot$ RMF-NL star ($\kappa_4 = -0.02 \pm 0.11$), the APR4 $1.8\,M_\odot$ star and the hot star S1 (2.0). For the hot stars S2 (1.4) and S2 (1.6), no fit meets the $\chi^2$ condition. The higher coefficients serve only as fit parameters.

\looseness=-1 Table~\ref{tab:kappa} gives $\kappa_4$ for 20 of the 26 sequences. The relative uncertainty of $\kappa_4$ is 4.6\%--14.4\% for nine of the ten RMF-NL and cold DD2 sequences, 5.0\% and 8.6\% for the 1.4 and $1.6\,M_\odot$ APR4 sequences and 3.0\%--13.7\% for nine of the 12 hot sequences. The $2.0\,M_\odot$ RMF-NL star is close to the maximum mass of the model, $2.014\,M_\odot$, and its $\kappa_2$ does not follow the decrease with mass seen in the other cold stars.

\looseness=-1 Figure~\ref{fig:df} shows how well the truncated expansion of $\operatorname{Re}\kappa$ reproduces the full-GR frequencies, for the ten RMF-NL and cold DD2 stars in panels (a)--(c). With $\kappa_0$ and $\kappa_2$ alone, the expansion overestimates their $f_{\rm GW}$ at every spin shown, by more than the error bars except at the three lowest spins of the $2.0\,M_\odot$ RMF-NL star. The error grows rapidly with spin, from 0.05--0.8~Hz at 435~Hz and 0.4--3.8~Hz at 582~Hz to 1.8--12.6~Hz at 716~Hz and 40--103~Hz near the mass-shedding limit. At 435, 582 and 716~Hz, the error is smallest for the most compact of these stars, the $2.0\,M_\odot$ RMF-NL star, which has the smallest $\eta$ at a given spin. It is largest for the least compact one, the cold $1.4\,M_\odot$ DD2 star, which has the largest $\eta$. Adding the $\kappa_4$ term reduces the error at 716~Hz by a factor of 3--5, to 1.0--4.1~Hz, and at 435~Hz to at most 0.1~Hz. The remaining error at 716~Hz is 2--8 times larger than the 0.2--0.6~Hz that follows from the uncertainty of $\kappa_4$, consistent with an error from the omitted higher-order terms. Close to the mass-shedding limit, the expansion with $\kappa_4$ still overestimates $f_{\rm GW}$ by 20--52~Hz, so neither expansion matches the full-GR frequencies there within their numerical uncertainty. No $\kappa_4$ curve is shown for the $2.0\,M_\odot$ RMF-NL star, whose $\kappa_4$ is not determined. The error bars stay below 2~Hz, and the residual with $\kappa_4$ is negative only at the lowest spin of three of these stars, by less than 0.002~Hz, within the error bars.

\looseness=-1 Figures~\ref{fig:df}(d)--(f) show the same test for the 1.4 and $1.6\,M_\odot$ APR4 stars and the hot stars. The $1.8\,M_\odot$ APR4 star is not shown because its $\kappa_2$ is too uncertain, and the $2.0\,M_\odot$ APR4 star has no coefficients. With $\kappa_0$ and $\kappa_2$ alone, the expansion again overestimates $f_{\rm GW}$ by more than the error bars, except at the lowest spin of S2 (1.4), S2 (1.6) and S1 (2.0). At 716~Hz, the overestimate is 3.2--4.3~Hz for the APR4 stars and 7.9--19.7~Hz for the hot stars that reach this spin. Adding the $\kappa_4$ term reduces it to 0.5--0.8~Hz and 4.1--8.7~Hz, respectively. No $\kappa_4$ curve is shown for S2 (1.4), S2 (1.6) and S1 (2.0), whose $\kappa_4$ is not determined. The residual with $\kappa_4$ is negative only at the one or two lowest spins of five hot stars, by less than 0.001~Hz.

\vspace{-0.3\baselineskip}
\subsection{Uncertainties and Excluded Spins} \label{app:uncert}
\looseness=-1 The uncertainty $E_{\rm tot}$ of $\operatorname{Re}\kappa$ is the sum of six terms. The angular term is the largest deviation of the accepted 16-point runs with $L = 8$--13 from their median. The radial term is the larger of the last radial refinements at $L = 8$ and 9. The quadrature term is the change from 32 to 48 quadrature points at $L = 8$, which is at least $10^{-7}$. It is measured at selected spins of each star and taken elsewhere as the larger change at the nearest tested spins below and above. For the $1.6\,M_\odot$ RMF-NL star, it is set to $10^{-7}$ up to 900~Hz and to $3.2\times10^{-6}$ above. The background-resolution term is the change for equilibria with a finer angular expansion. The cut term is the absolute difference between the medians of $\operatorname{Re}\kappa$ with and without the coupling cuts over the same truncations. Each uncut value comes from a continuation that restores the removed couplings while keeping an axial $l = 2$ fraction of at least 0.85. Otherwise it is an uncut state of that character near the first-order estimate, or an accepted solution of the uncut equations. The background-approximation term is the largest shift when the equilibrium is computed with a smaller central domain, fewer angular terms in it or a wider domain around the surface. It is measured at one to three spins of each sequence, at $\eta = 0.13$--0.49. At the other spins, it is scaled in proportion to $\operatorname{Re}\kappa - \kappa_0$, using the largest measured ratio. At the spins of Figures~\ref{fig:fgw} and \ref{fig:df}, $E_{\rm tot} = 3.9\times10^{-7}$--$1.8\times10^{-3}$, at most 1.8~Hz in $f_{\rm GW}$. In the cold stars, its largest term is most often the background-approximation term below $\eta = 0.3$ and the angular term above. In the hot stars, the angular term is most often the largest. For $e$ we add the relative angular, radial, background-resolution and cut terms of $\operatorname{Im}\kappa$, the largest background-approximation shift of each star and an exterior term of $2.7\times10^{-6}$--$8.0\times10^{-3}$. The exterior term is the shift when the inner edge of the compactified domain moves from $x = 2$ to 3, computed at $L = 9$ or $L = 8$. Here $x$ is the radial coordinate of Appendix~\ref{app:modes}, which is 1 at the surface. For the cold stars, it is taken at the highest spin. For the hot stars, it is the largest shift among the accepted tests at $\eta = 0.30$--0.45. For S2 (1.4) and S2 (1.6), $E_{\rm tot}$ and $e$ also include the change for equilibria with a 1.5 times finer radial grid. At the points of Figure~\ref{fig:F}, $e = 0.02\%$--46\%, mostly from the angular term near mass shedding and from the cut term at 10 of the 11 points with $e > 15\%$.

\looseness=-1 Of the 447 computed spins, 404 have a complete budget and are used for frequencies, and 393 also for growth times. The two highest spins of the $1.4\,M_\odot$ nucleonic DD2 star, the highest of the 1.6 and $1.8\,M_\odot$ ones and the one to four highest spins of each hot star have no measured cut term and are not used. All of them lie above 93\% of $f_K$. Five spins of the 1.6 and $1.8\,M_\odot$ APR4 stars, at 205--473~Hz, have only one accepted 16-point run, so their angular term is not measured. The radial term is not measured at the two lowest spins of S3 (2.0). These spins are not used either. Eleven spins serve only for frequencies. At eight of them, including the highest of the $1.4\,M_\odot$ RMF-NL star and two each of the 1.6 and $1.8\,M_\odot$ nucleonic DD2 stars, $\operatorname{Im}\kappa$ deviates by more than 10\% from its median over the truncations. At the lowest spin of the $2.0\,M_\odot$ APR4 star, the last radial refinement changes $\operatorname{Im}\kappa$ by more than 10\%. At one spin each of the 1.6 and $1.8\,M_\odot$ APR4 stars, the relative uncertainty $e$ of $\operatorname{Im}\kappa$ exceeds 1. Growth curves can thus start at higher or end at lower spins than frequency curves. In the figures, no line is drawn across a spin that is not used. At 435.318, 582.14323 and 716.3556~Hz, $F$ is taken from a computed spin at exactly that frequency. The RMF-NL stars have such a spin only at 716~Hz. At 435 and 582~Hz, their $F$ comes from a cubic spline in $\nu^2$ through the used spins. Its uncertainty is the sum of the propagated point uncertainties and the difference from a monotone spline, which is at most 0.0035. For the $1.6\,M_\odot$ APR4 star at 435~Hz and for S1 (1.4) and S2 (1.4) at 582~Hz, the computed spin is not used and lies outside the range of spins used for growth times. We therefore give no $F$ there. S1--S3 (1.4) and S1--S3 (1.6) have no $F$ at 716~Hz, because they cannot rotate this fast. $F$ with $\rho = m_u n$ and $F$ with $\rho = \varepsilon/c^2$ come from the same eigenvalue and have the same $e$. At computed spins, $D_{\rm crit}$ lies between $D_{\rm crit}(1-e)$ and $D_{\rm crit}(1+e)$, and $F$ between $F/(1+e)$ and $F/(1-e)$ (Section~\ref{sec:uncert}). We estimate the spins at which the central values of $F$ with $\rho = m_u n$ cross unity by linear interpolation in $\nu$ between adjacent spins used for growth times.

\vspace{-0.3\baselineskip}
\subsection{Tests against Published Results} \label{app:tests}
\looseness=-1 For the model of LOM98, a Newtonian polytrope of index 1 with $M = 1.4\,M_\odot$ and $R = 12.53$~km, the growth time from Equation~(\ref{eq:lom98}) at $\eta = 1$ is 3.2570~s, in agreement with their 3.26~s. For a relativistic polytrope of index 1 with compactness $GM/(Rc^2) = 0.15$, we obtain $\kappa_0 = 0.59017$ with $L = 8$--10 and 16--24 points per domain, in agreement with 0.5902 from \citet{Idrisy:2014qca}. For the ten RMF-NL and cold DD2 stars, the difference between $\kappa_0$ and the realistic-EOS fit of \citet{Idrisy:2014qca} at the compactness of the nonrotating star is $-0.0007$ to $+0.0023$. This is comparable to the root-mean-square scatter of that fit, $2.0\times10^{-3}$, and corresponds to at most 1.7~Hz in $f_{\rm GW}$ at 716~Hz. The slow-rotation fit of \citet{Ghosh:2022ysj}, their Equation~(39), lies 3.3\%--5.6\% below our $\kappa_0$, which corresponds to 14--21~Hz at 716~Hz.

\looseness=-1 The frequency prescriptions of \citet{Andersson:2014wua} and \citet{Chirenti:2017ryx} express $\operatorname{Re}\kappa$ as $\kappa_0 + 4\kappa_2\Omega^2R^3/(3GM)$, where $\kappa_2$ is 0.29 in the first and a fit in compactness from relativistic Cowling calculations in the second. The first uses $M$ and $R$ of the nonrotating star, so its expression is $\kappa_0 + \kappa_2\eta$. The second uses the mass and volumetric radius of the rotating star, for which we take its gravitational mass and areal or equatorial circumferential radius. With our $\kappa_0$ as the zero-spin limit of both, the first reproduces our $f_{\rm GW}$ of these ten stars at 435, 582 and 716~Hz to within about 1.6, 3.2 and 4.2~Hz. The second deviates by $+0.4$ to $+9.0$~Hz with the areal radius and by $-20.4$ to $-0.3$~Hz with the equatorial circumferential radius, compared with our numerical uncertainty of about 0.1~Hz. The highest spins of these stars in Figure~\ref{fig:fgw}, 852--1218~Hz, lie far above the spins for which these prescriptions were derived. There, the first overestimates $f_{\rm GW}$ by 26--102~Hz, and the second deviates by $-26$ to $+18$~Hz or $-175$ to $-94$~Hz for the two radii, compared with our uncertainty of at most 1.8~Hz.

\looseness=-1 Our APR4 results agree with the full-GR calculation of \citet{Gao:2026lzf} for an APR4 star with baryon mass $2.0\,M_\odot$ and $M_0 = 1.743\,M_\odot$. Our results are interpolated to $M_0 = 1.743\,M_\odot$ and compared at the same $j = cJ/(GM^2)$, where $J$ and $M$ are the angular momentum and the gravitational mass of the rotating star. Our $\operatorname{Re}\kappa$ then exceeds their fit by 0.002--0.003 for $j = 0.2$--0.6, and our growth times are 7\% and 11\% longer at $j = 0.3$ and 0.65. At the same baryon mass, their star is 0.9\% smaller, which is expected to lower $\operatorname{Re}\kappa$ by about 0.002 and the growth time by about 7\%.

\vspace{-0.3\baselineskip}
\subsection{Hot Newborn Stars} \label{app:hot}
\looseness=-1 We extend our nucleonic DD2 model to finite temperature with the same couplings. The Fermi seas of nucleons, electrons and muons are replaced by Fermi--Dirac distributions of particles and antiparticles, and photons are added. All three stages are in $\beta$-equilibrium. In S1 and S2, electron and muon neutrinos are trapped, with a fixed lepton fraction $Y_L$ of electrons and electron neutrinos and zero muon-lepton number. In S3, the neutrinos have escaped. The entropy per baryon is the same throughout each star. Below $n = 0.22$~fm$^{-3}$ in S1 and S2 and 0.20~fm$^{-3}$ in S3, we take the nucleons and nuclei from the HS(DD2) table \citep{Hempel:2009mc,Typel:2009sy} and add the leptons and photons as in the core. The hot stars therefore have no cold crust. Along our isentropes, the mass fraction of heavy nuclei exceeds $10^{-3}$ up to 0.14--0.16~fm$^{-3}$. In uniform matter at densities of 0.10--0.83~fm$^{-3}$, temperatures of 5--51~MeV and electron fractions of 0.1--0.3, our model agrees with the table to $7.0\times10^{-5}$ in pressure and $5.4\times10^{-5}$ in entropy. A second implementation of our hot EOS in Julia reproduces all our hot-star tables to $1.2\times10^{-11}$ in pressure. For the perturbations we use the relation between pressure and energy density of each stage, as for the cold stars. For S2, at five densities between 0.25 and 1.2~fm$^{-3}$, the adiabatic index with frozen composition differs from that of this relation by at most 0.44\%. The equilibria, modes, coefficients and uncertainties are computed as for the cold stars, except as stated here and in Appendix~\ref{app:uncert}. In all runs of S1 and in the rapidly rotating runs of S2, one radial domain in the low-density layers is divided into six.

\bibliographystyle{aasjournalv7}
\bibliography{refs}

\end{document}